\documentclass[trackchanges]{aastex702}
\usepackage{textcomp}

\usepackage{url}
\usepackage{ulem}
\usepackage[utf8]{inputenc}
\usepackage{amssymb}
\usepackage{newunicodechar}
\newunicodechar{−}{\ensuremath{-}}

\shorttitle{Radio Properties of BBQSORS}
\begin{document}

\title{Radio Properties of BBQSORS: an Object
in Advanced Transition from Little Red Dot to Quasar}

%% A significant change from AASTeX v6+ is in the author blocks. Now an email
%% address is required for each author. This means that each author requires
%% at least one of the following:
%%
%% \author
%% \affiliation
%% \email
%%

\author[0000-0003-2737-5681]{Luis F. Rodr\'{\i}guez}
\affiliation{Instituto de Radioastronom\'{\i}a y Astrof\'{\i}sica\\
Universidad Nacional Aut\'onoma de M\'exico, Apdo. Postal 3-72, Morelia, Michoac\'an 58089, Mexico}
\email[show]{l.rodriguez@irya.unam.mx}
\author[0000-0002-3210-6307]{I. F\'elix Mirabel}
\affiliation{Instituto de Astronom\'{\i}a y F\'{\i}sica del Espacio (IAFE)\\
CONICET-Universidad de Buenos Aires, C1428 Buenos Aires, Argentina}
\email[show]{mirabelfelix@gmail.com}
%\author[0000-0003-1557-4931]{Rosa A. Gonz\'alez-L\'opezlira}
%\affiliation{Instituto de Radioastronom\'{\i}a y Astrof\'{\i}sica\\
%Universidad Nacional Aut\'onoma de M\'exico, Apdo. Postal 3-72, Morelia, %Michoac\'an 58089, Mexico}
%\email[show]{r.gonzalez@irya.unam.mx}
%\author[0000-0002-5635-3345]{Laurent Loinard}
%\affiliation{Instituto de Radioastronom\'{\i}a y Astrof\'{\i}sica\\
%Universidad Nacional Aut\'onoma de M\'exico, Apdo. Postal 3-72, Morelia, %Michoac\'an 58089, Mexico}
%\email[show]{l.loinard@irya.unam.mx}

%\collaboration{all}{The Terra Mater collaboration}

%% Use the \collaboration command to identify collaborations. This command
%% takes an optional argument that is either a number or the word "all"
%% which tells the compiler how many of the authors above the command to
%% show. For example "\collaboration[all]{(DELVE Collaboration)}" wil include
%% all the authors above this command.
%%
%% Mark off the abstract in the ``abstract'' environment. 
\begin{abstract}
We present an analysis of the radio emission of the source BBQSORS from 
0.144 to 3.0 GHz. The source has a radio luminosity orders of magnitude larger 
than that inferred from the upper limits to the cosmological Little Red Dots.
In the evolutionary sequence Little Red Dot → (U)LIRG → ordinary unobscured 
quasar, BBQSORS represents a more advanced stage than the source J2048. The 
radio spectrum shows a turnover 
at $\sim$0.188 GHz that cannot be accounted in terms of synchrotron self-
absorption or free-free absorption. 
\end{abstract}


\section{Introduction}

Several James Webb Space Telescope (JWST)
surveys have discovered at redshifts $z>$ 4 unexpected large populations of “Little Red Dots” (LRDs), extremely compact sources
with average effective radius of less than a few hundred pc, widths of broad emission lines of up to 2000 km s$^{-1}$,
and V-shaped spectral energy distributions 
\citep[SEDs;] []{2024ApJ...963..129M, 2025ApJ...986..126K, 2025ApJ...978...92L, 2025ApJ...991...37A}. 
These sources also have large bolometric luminosities, in the range of
$L_{\rm bol}\sim 10^{44}-10^{47}$
erg s$^{-1}$ \citep{Kokorev2024,Akins2025}, although \citet{Greene2025}
suggest that the luminosities may have been systematically overestimated
by approximately an order of magnitude.
LRDs reach a maximum density at $z \simeq$ 5 and show an exponential decline in numbers at redshifts z$<$4 \citep{2026A&A...706A..29B}. This implies that local ($z <$ 1) little red dot (LLRD) candidates and objects in transition
from LRDs to QSOs are scarce at $z \simeq$ 1-4.

The nature of the energy source that powers LRDs has been intensively debated since their discovery. As for quasars and ultra-luminous infrared galaxies (ULIRGs), 
the alternatives are gravitational energy released by accreting supermassive black holes (SMBHs) and/or nuclear energy from
exceptionally intense massive star formation. Several models have addressed this question through the analysis of the blue excess in the rest-frame ultraviolet (UV) SEDs of
LRDs \citep{2025ApJ...988L..22I, 2025arXiv251203130I}.

If LRDs at cosmic dawn are indeed rapidly growing BHs, it is puzzling that they are not detected or are very dim in soft X-rays
at less than 10 keV; they have not been detected in radio wavelengths, either. The absence of X-rays has been explained by cold gas absorption in
BH atmospheres with densities $n_H \ge 10^9$ cm$^{-3}$, column densities $N_H  \ge 10^{24}$ cm$^{-2}$, and turbulent velocities of
$\sim$500 km s$^{-1}$ \citep{2025MNRAS.538.1921M, 2026ApJ...997..364L}.

However, contrary to X-rays, radio emission from accreting BHs may not be totally or even partially absorbed by such column densities of cold gas. In fact, radio jets from accreting stellar mass BHs are easily observed, even when the soft X-rays are completely obscured \citep[][and references therein]{2026A&A...707L..17R}. If radio emission could be detected in LRDs, it may be possible to discriminate between radio feedback from BHs and that from massive stars, i.e., between the energy generated by highly accreting IMBH/SMBHs, and that produced by 
frequent supernovae (SNe) in rich clusters of massive stars.
Besides, radio emission may provide information to determine the specific phase in the evolution of the LRD studied, from
its birth at cosmic dawn, believed to be dominated by feedback from a rapidly growing IMBH, to an intermadiate (U)LIRG stage,
to the possible final post-LRD phase of a galaxy, which may end up with a dormant SMBH surrounded by an extended stellar component \citep{2026A&A...706A..29B}.

LRDs may not be completely radio “silent”. The black hole activity in the nuclei of galaxies may be commonly revealed
by the presence of a compact radio-jet or an unresolved radio core \citep{2004A&A...414..895F}.
Therefore, assuming that radio emission from LRDs at high redshifts may not have been detected because they reside at large distances and/or the observational capabilities are limited, we have initiated a search for radio emission from LLRDs and transitional objects between LRDs and QSOs
with the U.S. National Radio Astronomy Observatory (NRAO) Very Large Array (VLA) and Very Long Baseline Array (VLBA), with the expectation that it might help understand why LRDs at high redshifts are radio-silent, eventually leading to strategies that could result in the potential
radio detection of selected cosmological
analogs. 

Using data from both the VLA archives and the Very Large Array Sky Survey (VLASS), radio emission has been detected associated with several LLDRs: J1025+1402 and J1047+0739, at redshifts $z =$ 0.1-0.2 \citep{2026A&A...707L..17R}, J2048-0024, at a redshift of $z =$ 0.4332 \citep{2026ApJ..1009..217R},
and J092359+415736, at a redshift of 0.323
\citep{2026A&A...715L...3A}. Additionally, four LLRDs with detectable
radio emission have been recently reported by Wang et al. (2026, submitted to A\&A).
The most radio luminous of these sources is J2048-0024.
%J1047+0739 is relatively nearby ($z =$ 0.1682), radio faint, but clearly %detected (117$\pm$8 $\mu$Jy at 6.0 GHz). 

Here, we report the analysis of radio observations of a related source
at $z =$ 1.715: the Blackbody Quasar and Radio Source \citep[hereinafter BBQSORS,
as baptized by][]{2026arXiv260313736Z}. 
%J2048 hosts an overmassive BH with an extended starburst
%\citep{2026ApJ...999...30C}. J2048 is very interesting, because it is %comparatively very radio bright (3.1$\pm$0.1 mJy at 3.0 GHz), more %distant, and an obvious target for VLBA follow-up observations. In %Section 2, we present the properties of J2048, and in Section 3, %{\color{purple}its (?)} radio observations…
This source is very interesting because it not only is more radio-bright
than J2048-0024 (6.7 mJy versus 3.0 mJy at 3.0 GHz) but it
is also significantly more remote 
($z =$ 1.715 versus $z =$ 0.4332).
Its nature could well be more evolved than that of the LLRDs: 
a transitional object from LRD to QSO, as proposed by
\citet{2026arXiv260313736Z}. 
%They are obvious targets for VLBA follow-up observations.
In Section 2 we present the properties of BBQSORS, and in Section 3 we discuss the
radio survey observations considered here. In section 4 we analyze
how the radio parameters help in defining its nature.
A discussion is presented in Section 5 and our conclusions are
summarized in Section 6.

\section{BBQSORS}

BBQSORS is a recently identified active galactic nucleus that could 
represent a transitional stage between the LRDs and ordinary quasars. It was reported by \citet{2026arXiv260313736Z} based on Subaru Prime Focus 
Spectrograph (PFS) observations. It has a redshift of $z$ = 1.715 and was originally listed as a radio-bright quasar candidate from the 
VLASS/UNVEIL radio AGN catalog \citep{2025ApJS..281...22Z}. In what follows, we summarize its parameters, taken mostly from Zhong et al. (2026).
In contrast to LRDs, it is also detected in the X-rays.
Its rest-frame optical spectrum contains a very broad Mg II emission line (FWHM $\simeq$ 3400 km s$^{-1}$), supporting the presence of a massive outflow from an accreting supermassive black hole. Instead of the typical quasar power-law continuum, the UV-optical spectrum is remarkably well fitted by a blackbody with an effective temperature of about 10$^4$ K. The spectral energy distribution is reproduced with three thermal components:
$\sim$9700 K (believed to be tracing the central blackbody),
$\sim$1500 K (dust torus), and
$\sim$80 K (cold dust in the host galaxy).

BBQSORS appears to represent a stage in the gap between Little Red Dots and classical quasars. We propose an evolutionary sequence given by:
Little Red Dot → (U)LIRG protoquasars   → ordinary unobscured quasar.
In this scenario
LRDs are surrounded by a dense, optically thick cocoon of gas that hides the central engine.
As feedback from the growing supermassive black hole heats and disperses this cocoon, hotter gas ($\sim$10$^4$ K) becomes visible \citep{2026arXiv260313736Z}.
BBQSORS may represent precisely the end of
this protoquasar intermediate phase, where the cocoon is beginning to fragment and the quasar is emerging.
Eventually the obscuration disappears, producing a normal blue quasar.

Several observed properties of BBQSORS resemble those of LRDs:
i) thermal continuum rather than a standard AGN continuum,
ii) compact morphology,
iii) heavy obscuration,
iv) evidence for a dense envelope around the SMBH.
However, compared with typical JWST LRDs, BBQSORS differs in that:
i) it is radio loud,
ii) it is detectable in the X-rays,
iii) its hottest blackbody temperature ($\sim$10$^4$ K) is roughly twice the $\sim$5000 K envelope temperatures inferred for LRDs,
iv) the turnover in its continuum occurs at shorter wavelengths than in most LRDs.

The detection of relatively bright radio emission
is in contrast to known LRDs that are undetected in sensitive radio 
surveys \citep{Perger2025,Akins2025,Mazzolari2026,Orozco2026}. The study of BBQSORS suggests that
the radio emission from the central AGN and/or its relativistic jets have already become visible
as a result of the clearing of the surrounding cocoon.
Although the entire BBQSORS system has been treated as a single quasar, 
analysis of the Subaru data by 
\citet{2018PASJ...70S...8A}
reveals two 
sources separated by $0\rlap.{''}7$ (corresponding to $\sim$6 kpc), which suggests a merger morphology. Such morphology is typical of Ultraluminous Infrared 
Galaxies \citep[ULIRGs;][]{1996ARA&A..34..749S}).
In fact, from the 
infrared Spitzer fluxes of this quasar in Table 2 of 
\citet{2026arXiv260313736Z},
it is inferred a total bolometric infrared luminosity 
L$\mathrm{_{IR} = L(8-1000~\mu m)}$ of about 
$\mathrm{3.8 \times 10^{12}~L_\odot}$, with a SFR between 380 and 650 
M$\mathrm{_\odot~yr^{-1}}$.

Thus, BBQSORS appears to be a warm ULIRG with a Seyfert spectrum that represents the transition stage between cool ULIRGs and optical quasars \citep{1988ApJ...328L..35S} and it
provides one of the strongest observational hints that at least some LRDs will evolve into ordinary quasars. A similar argumentation has been given for the sources Forge I and Forge II, that also seem to be objects in the transition from
LRDs to AGNs or quasars \citep{2026NatAs..10.1372F}.

\section{Survey Observations} \label{sec:obs}

\subsection{NRAO Very Large Array Survey (VLASS)}

We have developed our program to search for radio continuum emission from LLRDs and potential transitional sources
as follows. A first step looks for relatively bright ($>$ 0.5 mJy) sources in the NRAO VLASS. This survey is being made in S-band
(2-4 GHz, hereafter referred to as 3 GHz), covering the entire 
sky at Dec $\mathrm{> -40^\circ}$. Three
epochs of observation have been completed and the fourth and last one is currently underway. To search for the emission we use the interactive Hierarchical Progressive Survey (HiPS) images, available at \url{https://vlass-dl.nrao.edu/vlass/HiPS/MedianStack/Quicklook/}. This data format allows users to quickly browse and zoom into very large astronomical images.

BBQSORS was clearly detected in all four epochs available, and the
individual images were analyzed to determine the flux density of the associated radio source. In Table 1 we show the epoch,
telescope, survey, central frequency, and angular resolution of the observations, as well as the flux density of the source.
A final image, made by averaging the VLASS four epochs, is shown in Figure 1. This averaged image provides good quality to determine the parameters
of the source, which we list in Table 2. The error of the radio position given is statistical; a more realistic error can be obtained
by adding in quadrature a systematic astrometric error of $0\rlap.{''}1$, appropriate for VLASS images \citep{2020PASP..132c5001L,
2021ApJS..255...30G}.
The deconvolved angular dimensions and position angle were
obtained fitting the image with the task \bf imfit \rm of CASA.
For this deconvolution we produced a synthesized beam
averaging images with the synthesized beams of
each epoch, assumed to be Gaussian ellipsoids, 
and fitting the resulting image
with a single Gaussian ellipsoid, whose dimensions and
position angle are given in the caption
of Figure 1. The source is resolved in its major axis, along a position
angle of $32\mathrm{^\circ} \pm 8\mathrm{^\circ}$, and unresolved in 
its minor axis.

\begin{deluxetable*}{cccccc}
%\digitalasset
\tablewidth{0pt}
\tabletypesize{\scriptsize}
\tablecaption{Surveys used in this paper \label{tab:description}}
\tablehead{\colhead{} &
\colhead{} & \colhead{} & \colhead{Frequency} & \colhead{Angular}  & \colhead{Flux Density} \\[-0.3cm ]
%\colhead{} & \colhead{} & \colhead{} & \colhead{} & 
%\colhead{Resolution}  & \colhead{} \\ [-0.2cm]
\colhead{Epoch} & \colhead{Telescope} &\colhead{Survey} & \colhead{(GHz)} & \colhead{Resolution} & \colhead{(mJy)}}
\startdata
2014-2024 & LOFAR & LoTSS & 0.144 & $\simeq 6{''}$ & 39.5$\pm$0.5  \\
1990-1996 & WSRT & WENSS & 0.325 & $\simeq 54{''}$ & 37.9$\pm$6.5  \\ 
1995-Apr-01 & VLA & NVSS & 1.40 &  $\simeq 45{''}$  & 12.6$\pm$1.1  \\ 
1997-May-02 & VLA & FIRST & 1.40 &  $\simeq 5{''}$  & 14.5$\pm$0.5  \\ 
2017-Dec-01 & VLA & VLASS & 3.00 &  $\simeq 3{''}$  & 6.6$\pm$0.2  \\
2020-Sep-01 & VLA & VLASS & 3.00 &  $\simeq 3{''}$  & 7.1$\pm$0.3  \\
2023-Feb-10 & VLA & VLASS & 3.00 &  $\simeq 3{''}$  & 6.7$\pm$0.2  \\
2025-Sep-10 & VLA & VLASS & 3.00 &  $\simeq 3{''}$  & 7.3$\pm$0.3  \\
\enddata
%\tablecomments{}
\tablecomments{The mosaics of LoTSS and WENSS were built from multiple runs and no single epoch can be given per source.}
\label{tab1}
\end{deluxetable*}

\begin{table}[ht]
\centering
\caption{Parameters of BBQSORS from the LotTSS and VLASS images}
\begin{tabular}{ccc}
\hline
%Column 1 & Column 2  \\
\hline
Parameter & LoTSS & VLASS \\
\hline
RA(J2000)  
& $14^h~ 19^m~ 11\rlap.^s603\pm0\rlap.^s001$ 
& $14^h~ 19^m~ 11\rlap.^s598\pm0\rlap.^s002$ \\
Dec(J2000) & $+52^\circ~ 05'~ 45\rlap.{''}78\pm0\rlap.{''}01$ & $+52^\circ~ 05'~ 45\rlap.{''}70\pm0\rlap.{''}01$\\
Frequency (GHz) & 0.144 & 3.0 \\
Flux Density (mJy) & 39.5$\pm$0.5 & 6.7$\pm$0.2 \\
Angular Dimension ($''; ^\circ$) & $3\farcs32 \pm 0\farcs04 \times 2\farcs72 \pm 0\farcs04 ; 54^\circ \pm 3^\circ$
& $1\farcs10 \pm 0\farcs15 \times \leq 0\farcs45; 32^\circ \pm 8^\circ$\\
Proper Size (kpc) & $28.8 \times  23.6$ & $9.55 \times \leq$ 3.91 \\
Brightness Temperature (K)  & $7.7 \times 10^4$ & $\geq 1.0 \times 10^4$ \\
\hline
\end{tabular}
 
\end{table}

\begin{figure}
    \centering
    \vskip-3.0cm
    \includegraphics[width=0.75\textwidth]{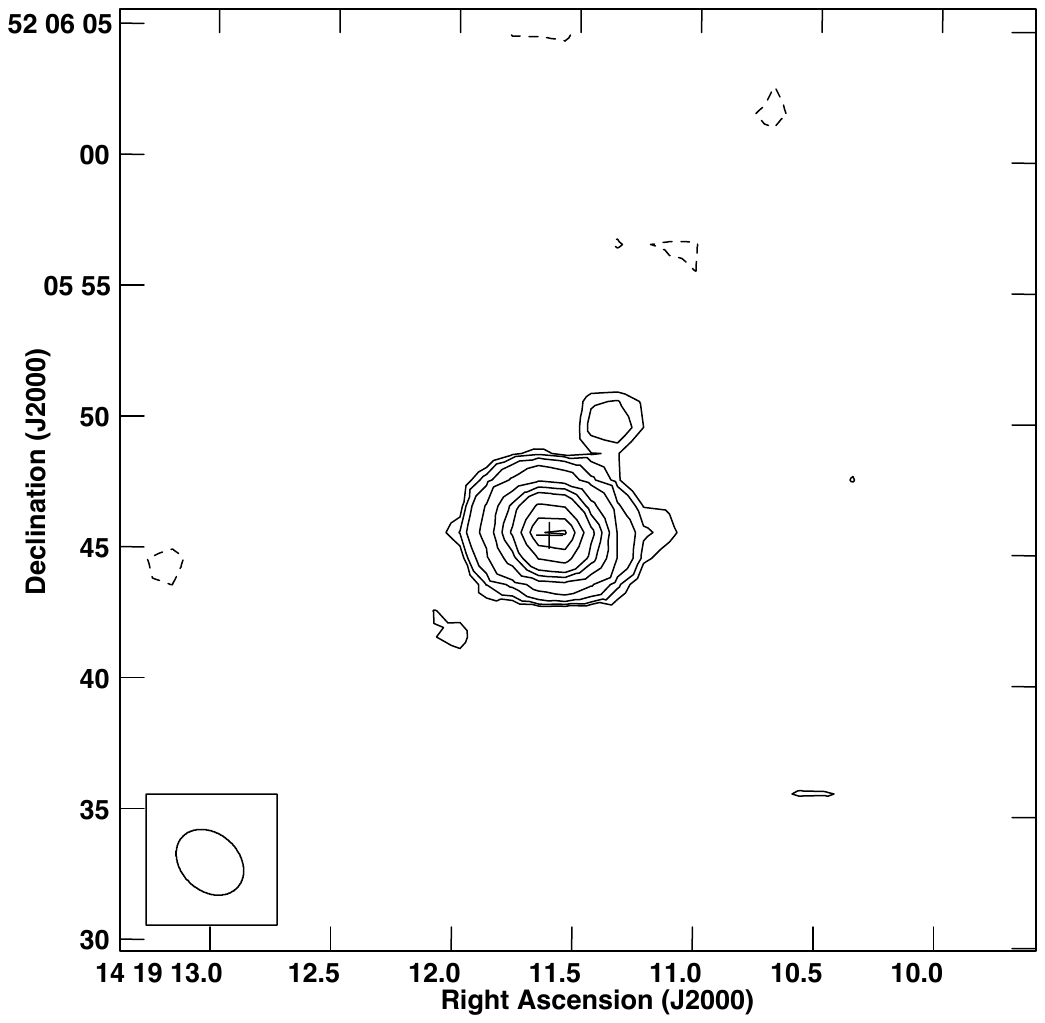} 
   \vskip-3.0cm     
    \caption{\scriptsize VLA contour 3.0 GHz image of BBQSORS made averaging the four epochs available from the
Very Large Array Sky Survey (VLASS).
        Contours are -4, -3, 3, 4, 6, 10, 20, 30,
40, 60, 80, and 100 times  
      50.0 $\mu$Jy beam$^{-1}$,  
      the rms noise in this region of the image.
     The average synthesized beam ($2\rlap.{''}86 \times 2\rlap.{''}19; +48^\circ$)
      is shown in the bottom left corner.
      The cross marks the UV-optical position of the source from Zhong et al. (2026). The morphology of the source consists of a marginally resolved main
      component with a faint protuberance to the NW and a marginal blob
      to the SE that may be tracing a two-sided kpc jet.}
    \label{fig:VLASORSFig1}
\end{figure}

\subsection{Other Surveys}

BBQSORS was detected in several other surveys: 
the NRAO VLA Sky Survey Catalog (NVSS), the
Faint Images of the Radio Sky at Twenty-cm (FIRST), the Westerbok Northern
Sky Survey (WENSS) and the LOFAR Two-meter Sky Survey (LoTSS). 
The observing frequencies and
the resulting flux densities are given in
Table 1. In Figure 2 we show the contour image of BBQSORS at 0.144 GHz from
LoTSS.

\begin{figure}
    \centering
    \vskip-3.0cm
    \includegraphics[width=0.7\textwidth]{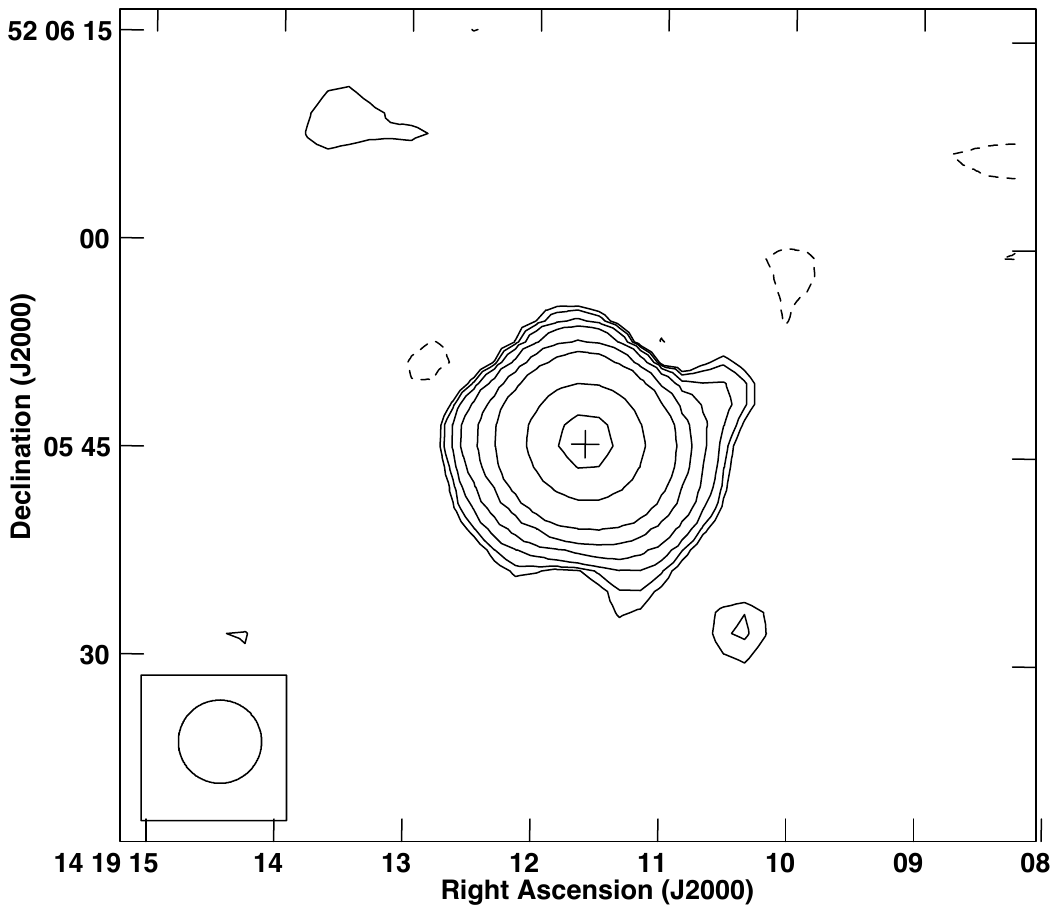} 
   \vskip-3.0cm     
    \caption{\scriptsize LoTSS contour 0.144 GHz image of BBQSORS. 
        Contours are -4, -3, 3, 4, 6, 10, 20, 40,
150, and 350 times  
      70.0 $\mu$Jy beam$^{-1}$,  
      the rms noise in this region of the image.
     The restoring circular beam, with a Half Power Full Width of $6\rlap.{''}0$ 
      is shown in the bottom left corner.
      The cross marks the UV-optical position of the source from Zhong et al. (2026). The morphology of the source consists of a marginally resolved main
      component (see Table 2) with faint protuberances to the NW and S.}
    \label{fig:LoTSSSORSFig1}
\end{figure}

\section{Analysis}

\subsection{Radio Parameters of BBQSORS}

Using the
Javascript calculator from Wright (2006) and
assuming a flat Planck $\Lambda$CDM cosmology with
$\rm H_0 = 67.4\,\mathrm{km\,s^{-1}\,Mpc^{-1}}$,
$\Omega_{\rm m} = 0.315$, and
$\Omega_\Lambda = 0.685$ \citep{2020A&A...641A...6P},
we find that, for a source with $z=$ 1.715, the angular diameter distance is $D_A$ =
1791 Mpc and the luminosity distance is $D_L$ = 13205 Mpc. The proper size of the source is given by $l = D_A \theta_S$ (with $\theta_S$ in radians), which results in a
 proper size of the source along its major axis of 9.55 kpc
 at 3.0 GHz and of 28.8 kpc at 0.144
 GHz. The morphology of BBQSORS and similar sources will be greatly improved
 with the next generation of interferometers, in particular the
 next generation VLA (ngVLA).

The rest-frame brightness temperature of a source is given by \citep{2016era..book.....C}:

\begin{equation}
T_b =  1.22 \times 10^3 (1 + z)  \Biggl[{{S_\nu} \over {\rm mJy}}\Biggr] \Biggl[{{\nu} \over {\rm GHz}}\Biggr]^{-2}
\Biggl[{{\theta_S} \over {''}}\Biggr]^{-2}, 
\end{equation}

\noindent which gives $T_b \geq$ $1.0 \times 10^4$ K at 3.0 GHz
and of $7.7 \times 10^4$ K at 0.144 GHz. The large brightness temperature of the 0.144 GHz emission rules out that the 
low frequency turnover of the
spectrum (see below) is due to free-free absorption by photoionized gas,
where a value of $T_b \simeq 10^4$ K is expected. A synchrotron
self-absorption is apparently favored but, as we will see below, this 
interpretation is also problematic.
%As in the case of the proper size of the
%source, the rest-frame brightness temperature lower limit is not %stringent, and higher angular resolution observations are required to %improve it.

The size of the source at 0.144 GHz is much larger than that at 3.0 GHz (see Table 2). This suggests that at low frequencies the emission
may be coming from extended radio lobes. The fact that at 3.0 GHz the source is unresolved in one dimension also favors a collimated outflow interpretation.
Again, higher angular observations are
needed to test this hypothesis.

\subsection{Spectrum}

We have used the flux densities of Table 1, as well as the one derived from the average image from all four VLASS
epochs, to determine the radio spectrum
of the source. In Figure 3 we show the flux densities as a function of frequency,
which indicate that the synchrotron emission turns over
at low frequencies. We have fitted the spectrum with a
function that takes into account the turnover:

\begin{equation}
S_\nu = S_m \left({{\nu} \over {\nu_m}} \right)^{5/2} \left({{1-exp \left[-\left({{\nu} \over {\nu_m}} \right)^{\alpha-{5/2}}\right]}} \right) \left(1 - e^{-1} \right)^{-1},
\end{equation}

\noindent where $S_\nu$ is the flux density at frequency $\nu$,
$S_m$ is the flux density at the turnover frequency of $\nu_m$
and $\alpha$ is the spectral index at high frequencies, where the emission is optically thin and we are following the convention $S_\nu \propto \nu^\alpha$.
A least-squares fit, shown in Figure 3, gives $S_m$ = 53.3$\pm$4.1 mJy, 
$\nu_m$ = 0.188$\pm$0.009 GHz and $\alpha$ = -0.91$\pm$0.05

\begin{figure}
    \centering
    \vskip-2.0cm
    \includegraphics[width=0.5\textwidth]{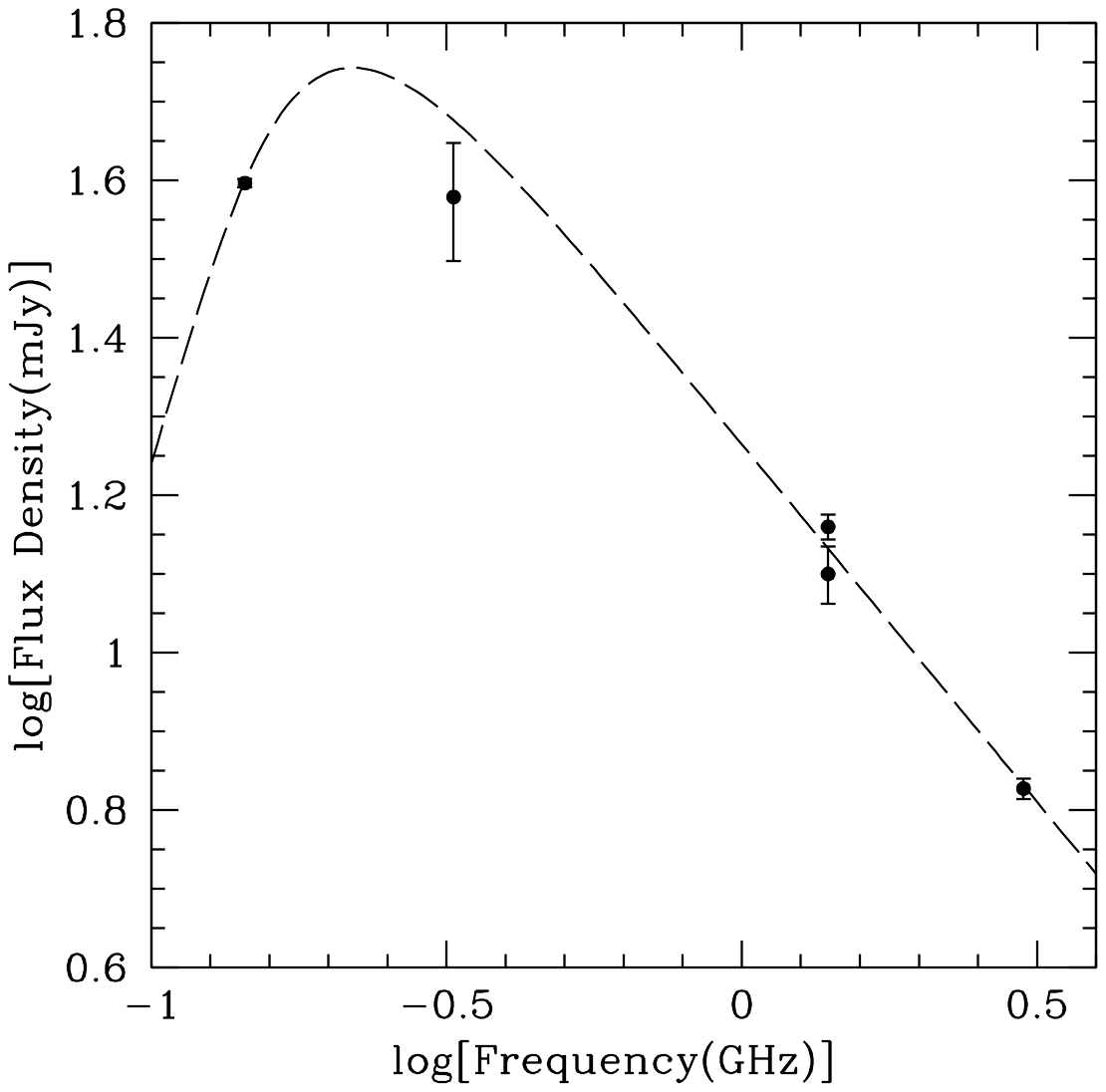} 
   \vskip-2.5cm     
    \caption{\scriptsize Flux density of BBQSORS as a function of frequency. The dashed line indicates the 
    least-squares fit to the data, as described in the text.}
    \label{fig:BBQSORSSpIn}
\end{figure}
%\end{document}

From the parameters of BBQSORS we use the relation 
\citep{Kellermann1969,Kellermann1981,Marscher1983}:

\begin{equation}
B_{\rm SSA} \simeq 3.73 \times 10^{13}
\frac{(\theta_{\rm m}/arcsec)^{4}(\nu_{\rm m}/GHz)^{5}}
{(S_{\rm m}/mJy)^{2}(1+z)}{}
\quad {\rm G}
\end{equation}

\noindent
to determine the magnetic field inferred under the assumption of
synchrotron self-absorption.
We obtain an extremely large value of $B_{\rm SSA} \simeq 9.2\times 10^{7}$ G.
Similarly unphysical magnetic fields
for an extragalactic radio source
have been obtained in other radio sources when their
spectral turnovers are interpreted as due to synchrotron
self-absorption. For example, values of
$10^3$--$10^6$ G were inferred for a component of
IRAS 15480-0344 \citep{Castangia2019}, while a value
of approximately $1.3\times10^{15}$ G was obtained
for the diffuse radio emission of M51
\citep{Gajovic2024}. In both cases, the extreme
magnetic fields were interpreted as evidence against
synchrotron self-absorption as the origin of the
spectral turnover. Similarly, unusually large
magnetic fields inferred for the compact radio
sources J0428+3259 and J1511+0518 have been
interpreted as favoring free-free absorption
\citep{Orienti2008}. However, in our case the free-free hypothesis 
is also untenable given the large brightness temperature at 
low frequencies.

These results suggest that
the observed turnover in our source is unlikely
to be caused by synchrotron self-absorption,
unless the intrinsic emitting region is
substantially smaller than the measured
angular size. One possibility is that the radio emission of the source 
is coming from a large number of SNe remnants, so that the filling factor of
the emission is much smaller than one. Sensitive VLBI observations may help
test this hypothesis.
Another possibility is that the emission is actually
very compact (lowering the required magnetic field) but
that it has been scattered by galactic
plasma along the line-of-sight 
\citep{1998ApJ...493..666T, 2017isra.book.....T}.
However, BBQSORS has a 
large galactic latitude of $l \simeq 60^\circ$ that makes this hypothesis unlikely.
A test for this last proposition would be the determination
of the angular size of the source as a function of wavelength around the
turnover frequency.
In the case of plasma scattering, a dependence of $\theta \propto \lambda^2$
is expected.

\subsection{The Radio Luminosity of BBQSORS}

The radio luminosity $L_{\rm R}$ between the rest frequencies $\nu_2$ and $\nu_1$ of a cosmological source at a given $z$ is calculated using
the following equation:

\begin{equation}
{L_{\rm R \it} = 4 \pi ~ D_ {\rm L \it}^2 ~ S_\nu ~ (1+z)^{-(\alpha+1)} \nu^{-\alpha} (\nu_2^{\alpha + 1}} -
\nu_1^{\alpha + 1})/(\alpha + 1).
\end{equation}

\noindent The radio luminosity has been estimated by assuming that the
power-law spectrum, $S_\nu \propto \nu^{\alpha}$,
is valid between 1 and 10 GHz.
%, that is that
% $\nu_2$ = 10 GHz and $\nu_1$ = 1 GHz.
In this frequency
range, spectral curvature
is typically minimal \citep{1992ARA&A..30..575C}.
For the parameters of BBQSORS,
we obtain $L_{\rm R} 
 = 8.9 \times 10^{42}$ erg s$^{-1}$, nearly two orders of magnitude
larger than the radio luminosity of J2048, the radio-bright LLRD analog detected
by Rodriguez et al. (2026). The radio luminosity of BBQSORS places it near 
the logarithmic mean of the
range defined by radio-loud giant elliptical galaxies and quasars,
$10^{41-46}$ erg s$^{-1}$ \citep{1999qagn.book.....K}.

We can use the measured flux density of BBQSORS to predict the flux density
expected for an identical source located at cosmological distances.
For a radio source with a power-law spectrum given by
${S_\nu \propto \nu^\alpha}$,
the flux density measured at the same frequency and for two different $z$ values is given by:

\begin{equation}
\Biggl[{{S_\nu(z_1)} \over {S_\nu(z_0)}} \Biggr] = \Biggl[{{1 + z_0} \over {1 + z_1}} \Biggr]^{-(\alpha+1)} ~~ \Biggl[{{D_{\rm L} (z_0)}
\over {D_{\rm L} (z_1)}} \Biggr]^2,
\end{equation}

\noindent where $z$ is the redshift, $S_{\rm \nu}$ is the flux density, and
$D_{\rm L}$ is the
luminosity distance. In our case, the reference is BBQSORS.
The flux density for a source equal to BBQSORS,
located where the number density of LRDs peaks, i.e., $z$=5 ($D_{\rm L}$ = 47660 Mpc), is estimated by

\begin{equation}
{S_\nu(z = 5) = 8.4 \times 10^{-2} ~~ S_\nu(z = 1.715).}
\end{equation}

The expected flux density at 3.0 GHz is, then, $\simeq$0.57 mJy. This flux density
can be easily detected with the VLA at the 10$\sigma$ level in a matter of minutes.
Several groups have made extensive efforts to detect radio 
emission from cosmological LRDs.
\cite{2025A&A...693L...2P} compiled a sample of 919 photometrically 
identified LRDs and searched for radio counterparts in the VLASS and FIRST surveys, finding no case of
associated radio emission. The 3$\sigma$
upper limits for individual sources are $\sim$0.5 mJy,
comparable to the predicted estimate for a source similar to BBQSORS.
They also stacked empty-field cutouts, finding 3$\sigma$ upper limits of order tens of 
$\mu$Jy and no associated radio emission. A similar approach was followed by
\citet{2025ApJ...991...37A} who studied 434 photometrically selected LRDs in the COSMOS-Web field using the MeerKAT (1.4 GHz) and VLASS (3 GHz) surveys, 
making no detections
at the 3$\sigma$
upper limit of $\sim$0.5 mJy. Stacking of the empty fields produced 
3$\sigma$ upper limits of order 1 $\mu$Jy. \citet{2026A&A...706A.372M} studied
exhaustively in the radio at several
frequencies 37 JWST-selected broad-line AGNs in the GOODS-N field,
some of them with parameters in common with the LRDs. No radio detections were obtained. The relatively large radio luminosity of BBQSORS indeed supports the 
proposal that it is not an LRD but a more evolved source.

\section{Discussion}

LRDs in the early universe so far have been radio-silent for unknown reasons  \citep{2026A&A...706A.372M, 2025A&A...693L...2P, 2025A&A...694L..14L}. Several models have attempted to explain the absence of radio emission by invoking free-free absorption, synchrotron self-absorption, or the disruption of magnetic field coronae by super-Eddington accretion  \citep{2026A&A...706A.372M, 2025arXiv251121820D}.
Besides these models, a cooling mechanism of radio BH-jets that has not yet been considered is  Compton scattering by UV photons from massive stars on the highly relativistic electrons that produce the synchrotron emission of the BH-jets. For instance, in the case of stellar BH-X-ray binaries (XRBs), where the donor star is very luminous, as for example in Cygnus X-1, this dimming mechanism of the radio jets is very important, of several orders of magnitude
\citep{2022NewAR..9401642M}. This inverse Compton (IC) cooling by photons from massive stars affects the microscopic motions of the radiating ultra-relativistic electrons, suppressing the synchrotron radiation. This mechanism, however, does not affect the bulk motion of the ejecta. This may
explain why LRDs and other types of active galactic nuclei (AGN) galaxies with nuclear starbursts may be capable of producing energetic mechanical feedbacks with radio “dark” jets. If BH-jets in LRDs and AGN in general co-exist with nuclear clusters of massive stars, the BH-jets may be radio weak but still produce massive outflows. 

%However, the effect of IC cooling in the surface of an LRD does
%not appear to be dominant \citep{2026ApJ..1009..217R}.

Is IC cooling important in the intense radiation field expected for a model with an accreting seed black hole coevolving with a surrounding
nascent starburst, such as that proposed by \citet{2026ApJ..1000...90I}? Briefly, this model consists of a seed black hole with $M_{BH} = 10^{6-7}~ M_\odot$
embedded in a dense ionized gaseous envelope with radius of $\simeq 10^3$ au and a radiation luminosity of order $10^{11}~ L_\odot$, mostly in the red. The radiation energy density at the surface of this envelope (assumed to be an optically thick sphere with isotropic outward intensity) will be given by

\begin{equation}
u_{\rm rad}=9.1
\left(\frac{L}{10^{11}L_\odot}\right)
\left(\frac{R}{1000\ {\rm au}}\right)^{-2}
\ {\rm erg\,cm^{-3}}.
\end{equation}

\noindent Then, $u_{rad}$ = 9.1 erg s$^{-3}$. The equivalent magnetic field is 15 G, so relativistic plasma with magnetic fields similar to or below this value will be affected by IC cooling, with this mechanism competing with
or dominating synchrotron cooling. At a distance of 1000 au from a SMBH a 
magnetic field of order 10 G is estimated for plasma in the jets 
\citep{2012A&A...545A.113P, 2015SSRv..191..441H}. We then conclude that
IC cooling will suppress the synchrotron radio emission in the inner
jet scales.

In contrast, the starburst produces a luminosity of order $10^{10}~ L_\odot$,
an order of magnitude smaller, over a much larger volume and their photons 
do not cool significantly the synchrotron emission. We then conclude that the
high radiative luminosity of the dense ionized gaseous envelope could
explain the lack of detectable radio emission in LRDs.

\section{Conclusions}

We presented an analysis of the radio observations of the source BBQSORS,
reaching the following conclusions:

1) Its radio luminosity is two orders of magnitude larger than that of the
radio brightest local LRD analog, J2048-0024. Objects with
the radio luminosity of BBQSORS would be easily detectable at
cosmological distances, which is not the case for LRDs. 
This supports the
interpretation that BBQSORS is an object in advanced transition from LRD to quasar,
different from a cosmological LRD.

2) The observed flux density turnover at $\sim$0.188 GHz cannot 
be explained in terms
of synchrotron self-absorption or free-free absorption. High angular resolution
VLBI observations of the source may help resolve this problem.

3) BBQSORS consists of two sources separated by $\sim$6 kpc, with a total bolometric infrared luminosity $L_{IR} = L(8-1000 ~\micron) \simeq
3.8 \times 10^{12} ~L_\odot$, with a star formation rate of 380-650 $M_\odot~yr^{-1}$, which are typical properties of ULIRGs. In this context, we propose that BBQSORS represents an advanced stage in an evolutionary sequence given by: Little Red Dot → (U)LIRG → ordinary unobscured quasar, providing a strong observational hint that at least some LRDs finally evolve into ordinary quasars through an intermediate 
ULIRG evolutionary phase.
A less advanced case in this evolutionary sequence is that of J2048, with a bolometric infrared luminosity of $L(1-1000 ~\micron) \ge 10^{12}~L_\odot$ and a star formation rate of $\sim400 ~M_\odot~yr^{-1}$.

4) The morphology of the radio source of BBQSORS is consistent
with that of a two-sided jet from a marginally resolved main component with a faint protuberance to the NW and a marginal blob to the SE (Fig. 1). The proper size of the source along its major axis is of 9.55 kpc 
at 3.0 GHz and 28.8 kpc at 0.144 GHz.

5) The radio luminosity of BBQSORS places it near the logarithmic mean 
of the range defined by radio-loud giant elliptical galaxies and quasars of $10~^{41−46}~ erg~s^{−1}$. At a redshift z$\simeq$5 the expected flux density at 3.0 GHz would be $\simeq$0.57 mJy, which could be easily detected with the VLA at the 10$\sigma$ level in a matter of minutes. The radio non-detections of cosmological LRDs imply that BBQSORS is not an LRD, but a more evolved type of source that was still inexistent in the early Universe.

6) In the case of LRDs, IC cooling in the surface of the dense ionized gaseous envelope surrounding the SMBH will suppress the synchrotron
emission of the jets, possibly explaining the
radio silent nature of these sources. The radiation from a coevolving 
nuclear cluster of massive stars will not be important in this regard.

%% Please use the acknowledgment and contribution environments. This will
%% be anonomyized when the "anonymous" style option is used.
\begin{acknowledgments}
This research has made use of the SIMBAD database, operated at CDS, Strasbourg, France. LFR thanks the financial support
from grant CBF-2025-I-2471 of SECIHTI, México.
\end{acknowledgments}

%\begin{contribution}
%LFR was responsible for interpreting the data and for writing and submitting the manuscript.

%%This section gives authors the space to recognize author contributions. The text inside this environment is NOT counted towards the total word quanta. At a minimum, manuscripts are expected to include this text:

%All authors contributed equally to the Terra Mater collaboration.

%% But authors are expected to provide more specific details, e.g.
%%
%%SC was responsible for writing and submitting the manuscript.
%%WWM came up with the initial research concept and edited the manuscript.
%%OTS obtained the funding and edited the manuscript.
%%EBF provided the formal analysis and validation. He also edited the manuscript.
%%GEH Supervised the undergraduates, wrote the software and administers the project github and Zenodo repositories.
%%
%% Authors can use the Contributor Role Taxonomy (CRediT) at
%% https://credit.niso.org
%% for ideas on how write a good statement tailored to their needs.

%\end{contribution}
%% To help institutions obtain information on the effectiveness of their
%% telescopes the AAS Journals has created a group of keywords for telescope
%% facilities.
%
%% Following the acknowledgments section, use the following syntax and the
%% \facility{} or \facilities{} macros to list the keywords of facilities used
%% in the research for the paper.  Each keyword is check against the master
%% list during copy editing.  Individual instruments can be provided in
%% parentheses, after the keyword, but they are not verified.
\facilities{NRAO VLA, ALMA}

%% Similar to \facility{}, there is the optional \software command to allow
%% authors a place to specify which programs were used during the creation of
%% the manuscript. Authors should list each code and include either a
%% citation or url to the code inside ()s when available.
\software{astropy \citep{2013A&A...558A..33A,2018AJ....156..123A,2022ApJ...935..167A},
%          Cloudy \citep{2013RMxAA..49..137F},
 %         Source Extractor \citep{1996A&AS..117..393B}
          }

%% Appendix material should be preceded with a single \appendix command.
%% There should be a \section command for each appendix. Mark appendix
%% subsections with the same markup you use in the main body of the paper.
%%
%% Each Appendix (indicated with \section) will be lettered A, B, C, etc.
%% The equation counter will reset when it encounters the \appendix
%% command and will number appendix equations (A1), (A2), etc. The
%% Figure and Table counter will not reset.

\bibliography{BBQSORS}{}
\bibliographystyle{aasjournalv7}

%% This command is needed to show the entire author+affiliation list when
%% the collaboration and author truncation commands are used.  It has to
%% go at the end of the manuscript.
%\allauthors

%% Include this line if you are using the \added, \replaced, \deleted
%% commands to see a summary list of all changes at the end of the article.
%\listofchanges

\end{document}